\documentclass[journal]{IEEEtran}
\usepackage[T1]{fontenc}
\usepackage{amsmath,amssymb,graphicx,booktabs,siunitx,cite,url,multirow,xcolor}
\usepackage[caption=false,font=footnotesize]{subfig}
\usepackage[hidelinks]{hyperref}
\usepackage{orcidlink}
\usepackage{eso-pic}
\AddToShipoutPictureFG*{\AtPageUpperLeft{\put(0,-38){\makebox[\paperwidth][c]{\scriptsize\itshape Author's note: This is a preprint version of the article currently under review, which has been submitted to the IEEE for potential publication.}}}}
\begin{document}
\bstctlcite{IEEEexample:BSTcontrol}
\title{SSB-Echo Sensing for Temporal Beam Prediction Toward 6G ISAC}
\author{Abdulkadir~Kose\,\orcidlink{0000-0002-6877-1392}%
\thanks{A.~Kose is with the Department of Computer Engineering, Abdullah G\"ul University, Kayseri, T\"urkiye (e-mail: abdulkadir.kose@agu.edu.tr).}}
\maketitle

\begin{abstract}
In this letter, a sensing-assisted temporal beam prediction scheme is proposed for vehicles in integrated sensing and communication (ISAC). The gNB exploits the monostatic echo of its 5G NR synchronization signal block (SSB) beam sweep to sense the vehicle without additional resources. We first develop a Kalman filter that converts echo detections into beam probabilities. We then design a neural network that fuses them with the received power history. Simulations with the 3GPP Release-19 ISAC channel show that the proposed scheme approaches perfect position knowledge in line of sight (LOS) at high speed and remains robust under mixed LOS/non-LOS conditions.
\end{abstract}
\begin{IEEEkeywords}
5G/6G, ISAC, temporal beam prediction, SSB, V2X.
\end{IEEEkeywords}

\section{Introduction}
\IEEEPARstart{B}{eam} management in the millimeter-wave frequency range~2 of 5G New Radio (NR) establishes and maintains the transmit and receive beams of a link through beam sweeping, measurement, determination and reporting~\cite{giordani2018tutorial}. In the initial procedure (P-1), the gNB sweeps wide beams carried by the synchronization signal blocks (SSBs) of a periodic SSB burst, and the user equipment (UE) reports the reference signal received power (RSRP) of the beams; the selected beam is then refined with channel state information reference signals (CSI-RS) at the gNB (P-2) and at the UE (P-3). Since the sweeping overhead and latency grow with the number of beams and with mobility, beam selection is particularly challenging for vehicle-to-everything (V2X) users, whose best beam changes within hundreds of milliseconds. To reduce this overhead, 3GPP Release~18 studied artificial intelligence/machine learning (AI/ML) beam management~\cite{TR38843,xue2024ai,jayaweera20245gadvancedaimlbeammanagement}, with spatial-domain prediction, in which the best beam is inferred from the RSRP of a subset of beams, and temporal-domain prediction, in which the future best beam is predicted from past RSRP measurements. In temporal prediction, however, the accuracy degrades quickly as the prediction horizon grows, since past RSRP carries little information about where the user will move.

\begin{figure}[!t]
\centering
\includegraphics[width=0.8\columnwidth]{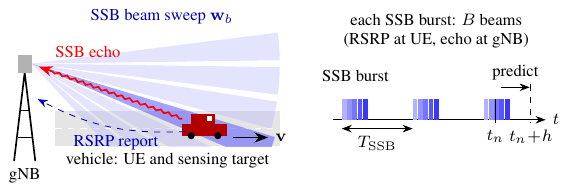}
\caption{SSB-echo-aided temporal beam prediction. Each SSB burst serves both the beam sweep and monostatic sensing of the vehicle that carries the UE.}
\label{fig:system}
\end{figure}

Integrated sensing and communication (ISAC), envisioned as a key feature of beyond-5G and 6G networks~\cite{liu2022integrated,GonzalezPrelcic2024}, provides an additional source of information, since the gNB can observe the user's vehicle directly. In 3GPP, sensing-assisted communication is being considered for 6G in Release~20 and beyond~\cite{varshney2026isac3gppevolution6g}, and Release~19 has standardized a channel model for ISAC evaluations~\cite{TR38901,liu2025comprehensive}. Sensing-assisted beam prediction has been studied with dedicated dual-functional radar--communication signals, where the vehicle state is tracked by an extended Kalman filter~\cite{liu2020radar} or by Bayesian message passing~\cite{yuan2020bayesian}, and the beam is steered toward the predicted position. Data-driven approaches map the measurements of separate radars, cameras or LiDARs to the best beam with deep learning, using real-world datasets~\cite{demirhan2022radar,alkhateeb2023deepsense}, and recent work processes the ISAC echo of the data signal with cross-attention networks to design predictive beamformers~\cite{park2026predictive}. In a deployed network, however, dedicated sensing signals and separate sensors consume time--frequency resources or add hardware.

Since the SSB burst is always transmitted, periodic and beam-swept, it can also serve as a sensing signal~\cite{awad2025ssb}. SSBs have been exploited for passive radar with a separate receiver~\cite{abratkiewicz2023ssb}, combined with the system information block~1 for downlink sensing~\cite{golzadeh2023downlink}, and processed as a monostatic radar signal at the gNB for multi-target detection and range, angle and velocity estimation~\cite{awad2025ssb}. To the best of our knowledge, however, the use of such SSB echoes for beam prediction has not been studied.

Motivated by this, we use the SSB burst, which already drives beam management, also as the source of sensing information for temporal beam prediction. The main contributions of this letter are summarized as follows.
\begin{itemize}
\item We propose SSB-echo-aided temporal beam prediction, in which the gNB detects the vehicle in the monostatic echo of its own SSB beam sweep. Hence, the sensing information requires no additional resources and is refreshed at the SSB rate.
\item We propose a hybrid predictor: a Kalman filter tracks the echo detections, its predicted position and uncertainty are converted into beam probabilities through the known beam patterns, and a neural network fuses these probabilities with the RSRP history and track features.
\item Using the 3GPP Rel-19 ISAC channel coupled with a spatially consistent communication channel, we evaluate the accuracy and the RSRP loss versus speed and prediction horizon in LOS and mixed LOS/NLOS vehicular scenarios.
\end{itemize}

\section{System Model}\label{sec:system}
Consider the downlink of a millimeter-wave cellular system in which a gNB serves a vehicle-mounted UE, as shown in Fig.~\ref{fig:system}. The gNB is equipped with a transmit uniform planar array (UPA) of $N_\mathrm T$ elements and a co-located receive UPA of $U$ elements for sensing, while the UE is equipped with $N_\mathrm U$ elements. The vehicle that carries the UE is also the sensing target of the gNB.

\subsection{Beam Sweeping and RSRP}
The gNB transmits an SSB burst every $T_\mathrm{SSB}$, i.e., at $t_n=nT_\mathrm{SSB}$, and the $b$th SSB of the burst is beamformed with $\mathbf w_b=\mathbf a_\mathrm T^*(\phi_b,\vartheta_0)/\sqrt{N_\mathrm T}$, $b=1,\dots,B$, where $\mathbf a_\mathrm T(\phi,\vartheta)$ denotes the transmit array response at azimuth $\phi$ and elevation $\vartheta$, and the beam azimuths $\phi_b$ are uniformly spaced over the sector at a common elevation $\vartheta_0$. With receive beam $\mathbf v_r$, $r=1,\dots,R$, the signal received by the UE on subcarrier $k$ of the $b$th SSB is
\begin{equation}
y_{r,b}[k]=\sqrt{P_\mathrm{RE}\,\beta[n]}\;\mathbf v_r^{\mathsf H}\mathbf H(t_n,f_k)\,\mathbf w_b\,s_b[k]+\mathbf v_r^{\mathsf H}\mathbf n[k],
\label{eq:rx}
\end{equation}
where $\mathbf H(t,f)\in\mathbb C^{N_\mathrm U\times N_\mathrm T}$, $\beta[n]$, $P_\mathrm{RE}$, $s_b[k]$ and $\mathbf n[k]$ denote the small-scale channel matrix, the path loss including shadowing, the energy per resource element (RE), the known SSB symbol with $|s_b[k]|=1$ and the receiver noise, respectively. As in~\cite{TR38843}, the beam quality is measured by the reference signal received power (RSRP), which for beam pair $(r,b)$ at burst $n$ is
\begin{equation}
\mathrm{RSRP}_{r,b}[n]=\frac{P_\mathrm{RE}\,\beta[n]}{|\mathcal K_\mathrm{S}|}\sum_{k\in\mathcal K_\mathrm{S}}\big|\mathbf v_r^{\mathsf H}\mathbf H(t_n,f_k)\,\mathbf w_b\big|^2,
\label{eq:rsrp}
\end{equation}
where $\mathcal K_\mathrm S$ is the set of measured SSB subcarriers. Accordingly, the best gNB beam at time $t$ is $b^\star(t)=\arg\max_{b}\max_{r}\mathrm{RSRP}_{r,b}(t)$.

\subsection{Channel Models}
We adopt the 3GPP channel model of TR~38.901~\cite{TR38901} for both the communication and the sensing links. For the gNB--UE link, the $(u,s)$th entry of $\mathbf H(t,f)$ is given by the clustered model
\begin{equation}
\begin{aligned}H_{u,s}(t,f)=\sum_{c=1}^{C}\sum_{m=1}^{M} g_{c,m}\,
&e^{j\frac{2\pi}{\lambda}(\hat{\mathbf r}_{\mathrm{rx},c,m}^{\mathsf T}\mathbf d_{\mathrm{rx},u}+\hat{\mathbf r}_{\mathrm{tx},c,m}^{\mathsf T}\mathbf d_{\mathrm{tx},s})}\\
&\times e^{j2\pi(\nu_{c,m}t-f\tau_c)},\end{aligned}
\label{eq:cdl}
\end{equation}
where $g_{c,m}$, $\nu_{c,m}$ and $\tau_c$ denote the complex gain (including field patterns and polarization), the Doppler shift and the delay of ray $m$ in cluster $c$, and $\hat{\mathbf r}$ and $\mathbf d$ denote the unit vectors of departure or arrival and the element positions. The parameters evolve with the vehicle position according to the spatial-consistency procedure of~\cite{TR38901}.

For monostatic sensing at the gNB, we adopt the Release~19 ISAC extension of~\cite{TR38901} (see also~\cite{liu2025comprehensive}). The vehicle is a single scattering point with an angle-dependent radar cross-section (RCS), and the target channel concatenates a gNB--target and a target--gNB link, each with a line-of-sight (LOS) ray and clustered multipath, whose coupled ray pairs form the path set $\mathcal P$. Path $p\in\mathcal P$ has power $P_p=\sigma_\mathrm{D}\min\{\sigma_{\mathrm{S},p},\sigma_{\mathrm{S},\max}\}P^{(1)}_{p}P^{(2)}_{p}$, where $P^{(1)}_{p}$ and $P^{(2)}_{p}$ denote the powers of the two coupled rays, and $\sigma_\mathrm D$ and $\sigma_{\mathrm S,p}$ denote the deterministic and stochastic RCS factors, respectively. Its coefficient has the form of~\eqref{eq:cdl}, with the departure angles of the first link, the arrival angles of the second link, delay $\tau_p$ and Doppler shift $\nu_p=(\hat{\mathbf r}^{(1)}_{p}+\hat{\mathbf r}^{(2)}_{p})^{\mathsf T}\mathbf v/\lambda$, where $\hat{\mathbf r}^{(1)}_{p},\hat{\mathbf r}^{(2)}_{p}$ point from the target toward the gNB along the two rays and $\mathbf v$ is the vehicle velocity. Both channels are driven by the same vehicle trajectory, and the LOS state of the target channel equals that of the communication channel.

\subsection{Problem Formulation}
Let $\mathcal I_n$ denote the information available at the gNB at burst $n$, i.e., the reported RSRPs and its own SSB echoes up to $t_n$. To reduce the sweep overhead at a future time $t_n+h$, the gNB transmits only a subset $\mathcal S_n\subset\{1,\dots,B\}$ of $|\mathcal S_n|=Q$ beams, which reduces the overhead of that burst by $1-Q/B$. The subset should maximize the probability of containing the best beam,
\begin{equation}
\max_{|\mathcal S_n|=Q}\ \Pr\{b^\star(t_n+h)\in\mathcal S_n\mid\mathcal I_n\}=\max_{|\mathcal S_n|=Q}\ \sum_{b\in\mathcal S_n}\pi_{n,b},
\label{eq:problem}
\end{equation}
where $\pi_{n,b}=\Pr\{b^\star(t_n+h)=b\mid\mathcal I_n\}$. The optimal subset therefore consists of the $Q$ beams with the largest posterior probabilities, and the problem reduces to estimating $\boldsymbol\pi_n=[\pi_{n,1},\dots,\pi_{n,B}]^{\mathsf T}$. For $Q=1$, the objective is the Top-1 accuracy. Unlike the RSRP-only temporal beam prediction model in~\cite{TR38843}, $\mathcal I_n$ here contains both the RSRPs and the SSB echoes.

\section{Proposed SSB-Echo Sensing and Beam Prediction}\label{sec:proposed}
\begin{figure*}[t]
\centering
\includegraphics[width=0.76\textwidth]{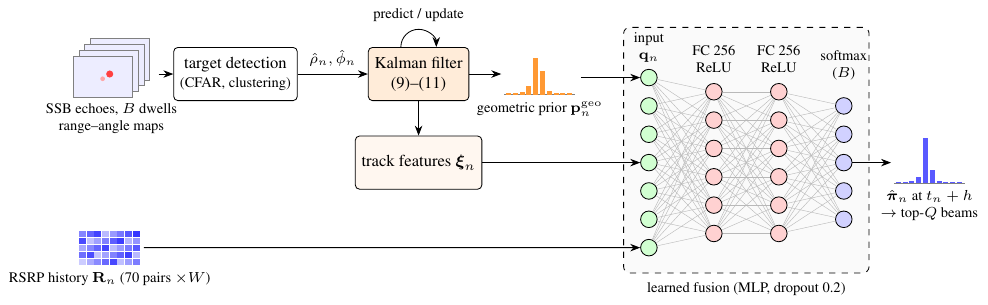}
\caption{Proposed hybrid predictor. The SSB-echo detections are tracked by a Kalman filter, whose predicted position and uncertainty give the geometric beam prior $\mathbf p^{\mathrm{geo}}_n$; an MLP fuses the prior with the RSRP history and the track features and outputs the beam probabilities $\hat{\boldsymbol\pi}_n$ at $t_n+h$.}
\label{fig:mlp}
\end{figure*}
\subsection{SSB-Echo Observation}
We assume that the gNB can receive while it transmits the SSB burst, with ideal self-interference suppression, as in the monostatic mode of~\cite{TR38901}, and that the static background echo is removed by clutter suppression. The SSB occupies $K=240$ subcarriers and $L=4$ OFDM symbols. Let $\Omega$ denote the set of SSB REs $(k,\ell)$ carrying the primary and secondary synchronization signals and the physical broadcast channel with its demodulation reference signal, as defined in TS~38.211~\cite{TS38211}. Since the gNB knows the transmitted symbols, it divides them out on $\Omega$. The resulting observation at the receive array for the $b$th SSB of burst $n$ is
\begin{equation}
\begin{aligned}\mathbf y_{b}[k,\ell]=&\sqrt{P_\mathrm{RE}}\sum_{p\in\mathcal P}\alpha_{p,b}\,\mathbf a_\mathrm R(\phi_p,\theta_p)\,e^{-j2\pi k\Delta f\tau_p}e^{j2\pi\nu_p\ell T_\mathrm s}\\&+\mathbf z_{b}[k,\ell]\end{aligned}
\label{eq:echo}
\end{equation}
for $(k,\ell)\in\Omega$ and zero otherwise, where $\alpha_{p,b}$ denotes the gain of path $p$ including the transmit beam $\mathbf w_b$, $\mathbf a_\mathrm R(\phi,\theta)\in\mathbb C^{U}$ the receive response at azimuth $\phi$ and zenith $\theta$, $\Delta f=\SI{120}{kHz}$, $T_\mathrm s$ the symbol duration including the cyclic prefix, and $\mathbf z_b[k,\ell]\sim\mathcal{CN}(\mathbf 0,N_0\mathbf I)$ with $N_0=k_\mathrm BT_0\Delta f\,F$ for noise figure $F$.

\subsection{Range--Angle Map and Detection}
The gNB processes each SSB as one transmit dwell of a beam-scanning sensor, following the OFDM sensing chain of~\cite{MW_ISAC5G}. First, range processing projects the observation onto the delay of range $\rho$,
\begin{equation}
\mathbf x_{b,\ell}(\rho)=\frac1K\sum_{k=0}^{K-1}\mathbf y_b[k,\ell]\,e^{j2\pi k\Delta f\,2\rho/c},
\end{equation}
on a range grid with spacing $\Delta R/4$, where $\Delta R=c/(2K\Delta f)=\SI{5.2}{m}$ is the range resolution. Second, angle processing forms the range--angle map
\begin{equation}
P_b(\rho,\phi)=\sum_{\ell=0}^{L-1}\Big|\frac{\mathbf a_\mathrm R^{\mathsf H}(\phi,\bar\theta(\rho))}{\sqrt U}\,\mathbf x_{b,\ell}(\rho)\Big|^2,
\label{eq:map}
\end{equation}
where $\phi$ spans 51 angles over $[-90^\circ,90^\circ]$, and $\bar\theta(\rho)$ is the zenith angle of a point at slant range $\rho$ and at the height of the scattering point, which is placed at half the vehicle height in~\cite{TR38901}. Hence, the zenith angle follows from the range, and only the azimuth is searched.

Third, each map $P_b$ is tested with the two-dimensional cell-averaging constant false alarm rate (CA-CFAR) detector (false alarm probability $10^{-3}$, training band $[4,6]$ cells, guard band set by the range and angle resolutions). Note that~\eqref{eq:map} is a square-law map, as assumed by the CA-CFAR threshold. The detections of all $B$ dwells are then merged by density-based clustering (DBSCAN)~\cite{3001460.3001507}, and the centroid of the strongest cluster gives the range and azimuth estimates $(\hat\rho_n,\hat\phi_n)$ with strength $\gamma_n$, the ratio of the cluster peak to the median of its map. Velocity is not resolved within one SSB (\SI{36}{\micro s}) and is estimated across bursts by the tracker.

\subsection{Kalman Filter Based Tracking}
The detections are tracked in the horizontal plane. The state of the vehicle at burst $n$ is $\mathbf s_n=[\mathbf p_n^{\mathsf T},\mathbf u_n^{\mathsf T}]^{\mathsf T}\in\mathbb R^4$, where $\mathbf p_n$ and $\mathbf u_n$ denote its horizontal position and velocity relative to the gNB.

\subsubsection{Measurement and Motion Models}Each detection gives the position measurement $\mathbf m_n=r_n[\cos\hat\phi_n,\ \sin\hat\phi_n]^{\mathsf T}$, where $r_n=\hat\rho_n\sin\bar\theta(\hat\rho_n)$ is the horizontal range, modeled as $\mathbf m_n=\mathbf H\mathbf s_n+\mathbf v_n$ with $\mathbf H=[\mathbf I_2,\ \mathbf 0_2]$ and $\mathbf v_n\sim\mathcal N(\mathbf 0,\mathbf C_n)$. With independent range and azimuth errors, the measurement noise covariance is
\begin{equation}
\begin{aligned}&\mathbf C_n=\mathbf J_n\begin{bmatrix}\sigma_\rho^2\sin^2\bar\theta&0\\0&\sigma_\phi^2\end{bmatrix}\mathbf J_n^{\mathsf T},\\
&\mathbf J_n=\begin{bmatrix}\cos\hat\phi_n&-r_n\sin\hat\phi_n\\\sin\hat\phi_n&r_n\cos\hat\phi_n\end{bmatrix},\end{aligned}
\label{eq:meas}
\end{equation}
where $\sigma_\rho$ and $\sigma_\phi$ denote the standard deviations of the range and azimuth errors, and $\mathbf J_n$ is the Jacobian of the polar-to-Cartesian conversion. Between two bursts, the vehicle follows the constant-velocity model~\cite{bar2001estimation}
\begin{equation}
\begin{aligned}&\mathbf s_n=\mathbf F\mathbf s_{n-1}+\mathbf w_n,\quad
\mathbf F=\begin{bmatrix}\mathbf I_2&T\mathbf I_2\\\mathbf 0_2&\mathbf I_2\end{bmatrix},\\
&\mathbf Q=q\begin{bmatrix}\tfrac{T^3}{3}\mathbf I_2&\tfrac{T^2}{2}\mathbf I_2\\\tfrac{T^2}{2}\mathbf I_2&T\mathbf I_2\end{bmatrix},\end{aligned}
\label{eq:cv}
\end{equation}
where $T=T_\mathrm{SSB}$, $\mathbf w_n\sim\mathcal N(\mathbf 0,\mathbf Q)$ is the process noise and $q$ is the power spectral density of the random acceleration.

\subsubsection{Kalman Prediction and Update}At each burst, the Kalman filter~\cite{bar2001estimation} first computes the predicted state and error covariance,
\begin{equation}
\hat{\mathbf s}_n^-=\mathbf F\hat{\mathbf s}_{n-1},\qquad
\boldsymbol\Sigma_n^-=\mathbf F\boldsymbol\Sigma_{n-1}\mathbf F^{\mathsf T}+\mathbf Q.
\label{eq:pred}
\end{equation}
For each of the up to three clusters, it then computes the innovation $\mathbf e_n=\mathbf m_n-\mathbf H\hat{\mathbf s}_n^-$, its covariance $\mathbf S_n=\mathbf H\boldsymbol\Sigma_n^-\mathbf H^{\mathsf T}+\mathbf C_n$ and the Mahalanobis distance $d_n^2=\mathbf e_n^{\mathsf T}\mathbf S_n^{-1}\mathbf e_n$, and associates the cluster with the smallest $d_n^2$ if it lies inside the 99\% validation gate, $d_n^2<\chi^2_{2,0.99}=9.21$. With the associated cluster, the Kalman gain, the updated state and the updated error covariance are
\begin{equation}
\begin{aligned}&\mathbf K_n=\boldsymbol\Sigma_n^-\mathbf H^{\mathsf T}\mathbf S_n^{-1},\quad
\hat{\mathbf s}_n=\hat{\mathbf s}_n^-+\mathbf K_n\mathbf e_n,\\
&\boldsymbol\Sigma_n=(\mathbf I_4-\mathbf K_n\mathbf H)\boldsymbol\Sigma_n^-,\end{aligned}
\label{eq:kf}
\end{equation}
whereas without an associated cluster the prediction is kept, so that the uncertainty grows. The track is initialized at a detection with $\hat{\mathbf s}_0=[\mathbf m_0^{\mathsf T},\mathbf 0^{\mathsf T}]^{\mathsf T}$ and a diagonal $\boldsymbol\Sigma_0$ with the position variances of $\mathbf C_0$ and velocity variances $\sigma_v^2$. If no cluster is associated for \SI{0.1}{s} while detections exist, the position is re-initialized at the strongest cluster, keeping the velocity estimate, and if no cluster is associated for \SI{0.5}{s}, the track is deleted. An extended Kalman filter on $(\hat\rho_n,\hat\phi_n)$ gave the same accuracy.

\subsubsection{Geometric Beam Prior}Finally, the geometric beam prior is obtained from the track. The track predicts the state at $t_n+h$ as $\hat{\mathbf s}_{n+h|n}=\mathbf F_h\hat{\mathbf s}_n$ with predicted error covariance $\boldsymbol\Sigma_{n+h|n}=\mathbf F_h\boldsymbol\Sigma_n\mathbf F_h^{\mathsf T}+\mathbf Q_h$, where $\mathbf F_h$ and $\mathbf Q_h$ follow from~\eqref{eq:cv} with $T$ replaced by $h$. Let $G_b(\mathbf p)=|\mathbf a_\mathrm T^{\mathsf T}(\phi(\mathbf p),\vartheta(\mathbf p))\mathbf w_b|^2$ denote the gain of beam $b$ toward a UE at horizontal position $\mathbf p$. The geometric beam prior is the probability that beam $b$ has the largest gain toward the predicted position,
\begin{equation}
p^{\mathrm{geo}}_{n,b}=\Pr\Big\{b=\arg\max_{b'}G_{b'}(\mathbf p)\Big\},
\label{eq:prior}
\end{equation}
where $\mathbf p\sim\mathcal N(\hat{\mathbf p}_{n+h|n},\boldsymbol\Sigma^{\mathrm{pp}}_{n+h|n})$ is the predicted position. We evaluate~\eqref{eq:prior} with 64 samples of $\mathbf p$, so that the prior spreads over neighboring beams near a beam boundary or when the track is uncertain. If no track exists, the prior is uniform, i.e., $p^{\mathrm{geo}}_{n,b}=1/B$.

\subsection{Learned Fusion}
The prior~\eqref{eq:prior} is reliable only when the track is mature and the best beam follows the geometry. We therefore fuse the prior with the RSRP history by a multilayer perceptron (MLP), Fig.~\ref{fig:mlp}, with input
\begin{equation}
\mathbf q_n=\big[\mathrm{vec}(\mathbf R_n)^{\mathsf T},\ \log(\mathbf p^{\mathrm{geo}}_n+\epsilon)^{\mathsf T},\ \boldsymbol\xi_n^{\mathsf T}\big]^{\mathsf T},
\end{equation}
where $\mathbf R_n$ collects the RSRP (in dB) of all 70 beam pairs over the last $W=8$ bursts and $\boldsymbol\xi_n$ contains the track features, i.e., the track flag, the time since the last association and since the track initialization, the predicted position standard deviation $\sqrt{\mathrm{tr}\,\boldsymbol\Sigma^{\mathrm{pp}}_{n+h|n}}$, the detection strength $\gamma_n$, $\max_b p^{\mathrm{geo}}_{n,b}$, and two flags that indicate whether the SSB with the strongest echo and the beam toward the track position equal the best beam reported by the UE. After z-score normalization, two hidden layers of 256 rectified linear units with dropout 0.2 and a softmax output give $\hat{\boldsymbol\pi}_n$, which estimates the posterior $\boldsymbol\pi_n$ in~\eqref{eq:problem}. The MLP is trained with the cross-entropy loss $-\sum_n\log\hat\pi_{n,b^\star(t_n+h)}$ using Adam with early stopping. Finally, following~\eqref{eq:problem}, the gNB selects the $Q$ beams with the largest $\hat\pi_{n,b}$ as the sweep set $\mathcal S_n$ of the burst at $t_n+h$.

\section{Numerical Results}
\begin{figure*}[t]\centering
\begin{minipage}[t]{0.48\textwidth}\centering\includegraphics[width=0.72\linewidth]{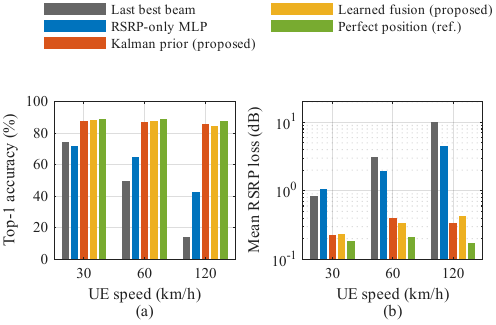}
\caption{LOS dataset, $h=\SI{640}{ms}$: (a) Top-1 accuracy and (b) mean RSRP loss versus UE speed.}\label{fig:speed}\end{minipage}\hfill
\begin{minipage}[t]{0.48\textwidth}\centering\includegraphics[width=0.72\linewidth]{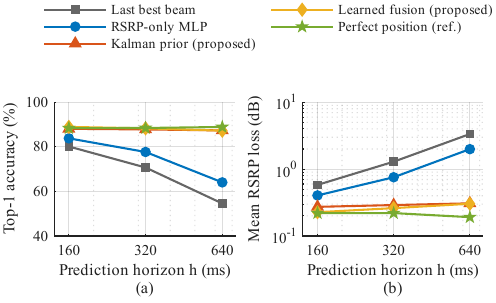}
\caption{LOS dataset, all speeds: (a) Top-1 accuracy and (b) mean RSRP loss versus the prediction horizon.}\label{fig:horizon}\end{minipage}
\end{figure*}

\subsection{Simulation Setup}
\begin{table}[t]\centering\caption{Simulation Parameters}\label{tab:params}\scriptsize
\setlength{\tabcolsep}{3pt}\begin{tabular}{@{}p{0.25\columnwidth}p{0.71\columnwidth}@{}}\toprule
Scenario & UMa, ISD \SI{200}{m}, one sector, gNB height \SI{25}{m}, $f_c=\SI{30}{GHz}$\\
Arrays & gNB Tx $4\times8\times2$ ($N_\mathrm T=64$), gNB Rx $2\times8\times2$ ($U=32$), UE $1\times4\times2$ ($N_\mathrm U=8$)\\
Beams & $B=10$, $\phi_b=-48^\circ{:}12^\circ{:}60^\circ$, $\vartheta_0=-20^\circ$; $R=7$\\
SSB & Case D, \SI{120}{kHz}, $T_\mathrm{SSB}=\SI{20}{ms}$\\
Mobility & 30/60/120 km/h, 2--\SI{10}{s}, Procedure B (\SI{1}{m}), UE rotation \SI{10}{RPM}\\
Sensing channel & TRP monostatic, ISAC-Automotive, RCS Model 2, coupling Option 1\\
Sensing & $P_\mathrm{tx}=\SI{40}{dBm}$, $F=\SI{7}{dB}$, $P_\mathrm{fa}=10^{-3}$; $q=\SI{0.5}{m^2/s^3}$, $\sigma_\rho=\SI{1}{m}$, $\sigma_\phi=\SI{1}{\degree}$\\
Datasets & 600 LOS (LOS probability 1) and 600 mixed LOS/NLOS trajectories; train/val/test 420/60/120\\
Predictor & MLP 256-256, $W=8$ (\SI{160}{ms}), Adam ($10^{-3}$, batch 512), 3 seeds\\\bottomrule
\end{tabular}\end{table}

The channels are generated with the MATLAB 5G Toolbox implementation of TR~38.901 and its Rel-19 ISAC extension, with the parameters in Table~\ref{tab:params}. For tractability, the target channel is computed from the per-path parameters of the ISAC model with analytic array responses (relative error $10^{-7}$), and the RSRP~\eqref{eq:rsrp} from the path gains of the communication model, which yields the same best beams as the waveform-level SSB measurement.\footnote{Four training trajectories of the LOS dataset were discarded due to non-finite path gains of the reference channel model.}

We compare the following predictors: the non-AI baseline of~\cite{TR38843} that keeps the last best beam; an RSRP-only predictor with the same MLP but without the sensing inputs; the Kalman prior alone, i.e., $\arg\max_b p^{\mathrm{geo}}_{n,b}$ (the last best beam when no track exists); and the proposed learned fusion. As a reference, we report the beam with the largest gain $G_b$ toward the true future UE position (perfect position), which is not an upper bound, since the fusion also uses the RSRP. Besides the Top-1 accuracy, we report the mean RSRP loss $\mathrm{RSRP}_{b^\star}-\mathrm{RSRP}_{\hat b}$ at $t_n+h$, where the RSRP of a gNB beam is maximized over the UE beams. All results are averaged over the test trajectories and the training seeds.

\subsection{Simulation Results}
For the SSB-echo sensing, the gNB detects an echo in 99.4\% of the 126{,}952 instants of the LOS dataset, and the strongest cluster lies within \SI{5}{m} of the scattering point in 88.7\% of the cases, with median (90th-percentile) errors of 0.60 (2.78)~m in range and 0.78 (1.89)$^\circ$ in azimuth. In 87.3\% of the instants, the SSB with the strongest echo is also the best gNB beam reported by the UE.

As shown in Fig.~\ref{fig:speed} for $h=\SI{640}{ms}$, the conventional predictors degrade quickly with speed: at \SI{120}{km/h}, the last best beam is correct in only 14.2\% of the cases and loses 10.1~dB on average, and the RSRP-only MLP still loses 4.5~dB. The Kalman prior, in contrast, keeps 85.9\% and 0.33~dB, close to the perfect-position reference (87.9\%, 0.17~dB). Over all speeds, the Kalman prior achieves 87.4\% and 0.31~dB, compared with 54.6\% and 3.35~dB for the last best beam and 64.1\% and 1.99~dB for the RSRP-only MLP. Of its 12.6\% errors, 7.6 points are shared with the reference, where multipath makes a non-geometric beam the best; the others are tracking errors, about half of them within \SI{0.5}{s} after a track initialization. The learned fusion matches the Kalman prior (87.3\%, 0.30~dB), since at this horizon the RSRP history adds little information beyond the geometry.

As shown in Fig.~\ref{fig:horizon}, the RSRP-based predictors degrade with the horizon, from 80.2\% (last best beam) and 83.8\% (RSRP-only MLP) at \SI{160}{ms} to 54.6\% and 64.1\% at \SI{640}{ms}. The Kalman prior and the learned fusion remain within 1.6 points of the perfect-position reference at all horizons. At the shortest horizon, the fusion slightly exceeds the reference (88.9\% versus 88.4\%), because the RSRP also captures cases in which multipath makes a non-geometric beam the best. With $h=0$, the echo alone selects the current best beam with an accuracy of 88.3\% and a mean loss of 0.26~dB (reference: 88.4\%, 0.22~dB), i.e., the gNB can select the SSB beam without the UE report.

\begin{table}[t]\centering
\caption{Accuracy (\%) / RSRP Loss (dB), Mixed LOS/NLOS, $h=\SI{640}{ms}$}\label{tab:mix}\footnotesize
\setlength{\tabcolsep}{4pt}\begin{tabular}{@{}lccc@{}}\toprule
Predictor & All & LOS & NLOS\\\midrule
Last best beam & 52.6 / 3.59 & 55.0 / 3.35 & 49.4 / 3.91\\
RSRP-only MLP & 53.8 / 3.38 & 57.9 / 2.88 & 48.3 / 4.06\\
Kalman prior & 54.2 / 6.00 & 83.6 / 1.12 & 14.9 / 12.54\\
Learned fusion & \textbf{67.8 / 2.50} & 82.8 / 1.07 & 47.7 / 4.40\\\midrule
Perfect position (ref.) & 56.3 / 5.78 & 89.5 / 0.18 & 11.8 / 13.27\\\bottomrule
\end{tabular}\end{table}

Finally, Table~\ref{tab:mix} considers an unknown LOS state, using a second dataset in which the LOS state of both channels follows the UMa LOS probability of~\cite{TR38901} (42.5\% NLOS); LOS/NLOS refer to $t_n+h$. In NLOS, the echo is detected in only 13.4\% of the bursts, and even the beam toward the true position is the best one in only 11.8\% of the cases. Consequently, the Kalman prior alone fails in NLOS, whereas the learned fusion learns from the track features and the RSRP history when to rely on the prior. It retains the LOS gain of the prior, performs comparably to the RSRP-only MLP in NLOS, and thus achieves 67.8\% and 2.50~dB overall, compared with 53.8\% and 3.38~dB for the RSRP-only MLP.

\section{Conclusion}
We have utilized the monostatic echo of the SSB beam sweep for temporal beam prediction. In LOS, the Kalman prior stays close to the perfect-position reference even at high speeds and long horizons, whereas the RSRP-based predictors degrade severely. In NLOS, the TR~38.901 beams arise from stochastic clusters that the radar cannot observe, so that sensing cannot help. When the LOS state is unknown, the learned fusion retains the LOS gain while performing comparably to the RSRP-only MLP in NLOS. Future work includes ray-traced environments, where sensing may also assist NLOS beams, TRP--UE bistatic sensing of surrounding buses and trucks to predict blockages, and multi-user scenarios.

\bibliographystyle{IEEEtran}
\bibliography{refs}
\end{document}